\documentclass[aps,prl,reprint,superscriptaddress,amsmath,amssymb]{revtex4-2}
\usepackage{graphicx}
\usepackage{bm}
\graphicspath{{figures/}}

\usepackage[unicode=true,bookmarks=true,bookmarksnumbered=false,bookmarksopen=false, breaklinks=false,pdfborder={0 0 0},pdfborderstyle={},backref=false,colorlinks=true]{hyperref}

\hypersetup{pdfborderstyle={},pdfborderstyle={},pdfborderstyle={},pdfborderstyle={},pdfborderstyle={},pdfborderstyle={},linkcolor=blue,citecolor=blue}

\usepackage{mathpazo}

\newcommand\beq{\begin{equation}}
\newcommand\eeq{\end{equation}}
\newcommand{\cL}{c_L}
\newcommand{\cc}{\alpha}
\newcommand{\phimono}{\phi_{\rm m}}

\newcommand{\phiL}{\phi_L}
\newcommand{\phib}{\phi_b}

\begin{document}

\title{Structure-Based Prediction of Jamming in Binary Hard-Sphere Mixtures}

\author{K. W. Desmond}

\affiliation{Independent Researcher, Doylestown, PA 18902, USA}
\author{A. Santos}
\affiliation{Departamento de F\'isica and Instituto de Computaci\'on Cient\'ifica Avanzada
(ICCAEx), Universidad de Extremadura, E-06006 Badajoz, Spain}
\author{M. L\'opez de Haro}
\affiliation{Instituto de Energ\'ias Renovables, Universidad Nacional Aut\'onoma de M\'exico,
Temixco, Morelos 62580, Mexico}

\date{\today}

\begin{abstract}
Predicting the density of disordered hard-sphere packings from particle sizes remains a central challenge in the physics of granular and amorphous materials. A thermodynamically motivated relation addresses this by mapping the packing fraction onto a ratio of three moments of the size distribution, scaled by a coefficient that is exact only as the size ratio diverges, but at finite ratios it underestimates the packing fraction. Here we correct that coefficient using the local geometry around a large sphere, measured by radical Voronoi tessellation. In the dilute-inclusion limit, the correction is associated predominantly with the excess volume in the surrounding layer of small particles; its interfacial geometry provides a scaling explanation for a leading inverse-size-ratio dependence. Nearly all of $1{,}613$ simulated packings lie above the uncorrected trend. The corrected coefficient brings them onto it with reduced scatter, to a root-mean-square deviation of $0.29\%$ of the mean packing fraction. These results link local structure to a macroscopic density and offer a geometrical route to predicting packing in size-disparate mixtures.
\end{abstract}

\maketitle

\emph{Introduction}---Predicting the packing density of particle mixtures
is relevant across several areas of physics and materials science.
Size grading affects the bulk density of powders and aggregates~\cite{SM68,F31},
while packing structure influences permeability in colloidal
materials~\cite{TP94}, the solid fraction of jammed emulsions~\cite{CCSB09},
and void ratios in soils~\cite{R22}. In each case the quantity of interest is the
density a disordered packing reaches, and predicting it from the size distribution alone
would let such mixtures be designed rather than tested.

At high density, such packings are described as random close
packed, a state known to depend on the method of preparation~\cite{TTD00}, though packing
densities tend to vary only slightly across a range of preparations~\cite{CBS10}.
Across these systems, a common
question is how particle-size disparity and local structure determine
a macroscopic packing density.
Binary hard sphere packings provide a model system in which to isolate this
connection~\cite{TS10}, and a standard reference in studies of glasses and dense
fluids~\cite{DST06,SYH20}.
Their results underpin models of multi-component and continuous size
distributions~\cite{R22,SO85,B06,ACZMMZ23}, and complement direct studies of
polydisperse packings~\cite{KTS02,FG09}.
Here we generate binary packings with an inflation protocol ending in a dense,
non-overlapping configuration~\cite{rcpgenerator}. Connecting their local structure to a
theoretical description shows both what sets the packing density and how to predict it.

Particle-size distributions can strongly affect random close packing density, and this
dependence is not captured by a single measure of distribution width: at
fixed polydispersity, for example, changing the skewness can change the
packing fraction~\cite{DW14,SM68,SO85}. Descriptions in terms of a few
moments are nevertheless attractive because they reduce a complicated
distribution to a small number of measurable quantities. Several such
approaches predict packing fractions for polydisperse or binary
systems~\cite{FG09,B06,CCSB09,DJM10,ACZMMZ23}. In particular, a
thermodynamically motivated rule maps a ratio of three moments onto the
monodisperse result~\cite{SYHOO14}; related work has extended moment-based
descriptions to dense and jammed packings~\cite{SH23,SH26}.

The moment-based rule is economical, but its accuracy at finite size ratio
raises a structural question: what local feature accounts for the
correction to the rule? We show that, in the dilute-inclusion limit, this
correction can be related to the local volumes around a large sphere,
measured using radical Voronoi tessellation. The resulting geometrical
description identifies the surrounding layer of small particles as the
leading contribution and provides a scaling explanation for the observed
inverse-size-ratio dependence. Continued to finite compositions, the
structure-based relation predicts the simulated packing densities across
the range studied.

\textit{A moment-based rule from thermodynamic consistency}---Suppose that the excess free energy of a hard-sphere mixture, whether discrete
or polydisperse, depends on the number-density distribution $f(\sigma)$
only through the total density and its first three moments,
\beq
M_n[f]=\int_0^\infty \mathrm{d}\sigma\,\sigma^n f(\sigma),
\quad n=1,2,3.
\eeq
Thermodynamic consistency then determines a mapping between the equation of
state of the mixture and that of the corresponding monodisperse
fluid~\cite{S12,SYHOO14,SYH20}. This approach has subsequently been extended
to dense hard-sphere packings~\cite{SH23}. Extrapolating the resulting
relation to the packing state considered here, and defining
$Y=\phi/(1-\phi)$ and $K=\phimono/(1-\phimono)$, where $\phi$ and
$\phimono$ are the random close packing fractions of the mixture and its monodisperse
reference, respectively, gives
\begin{equation}
\label{eq:rule0}
Y[f]=K\,\lambda[f],
\quad
\lambda[f]=\frac{M_1[f]M_3[f]}{M_2[f]^2}.
\end{equation}
Thus, once the monodisperse reference is specified, the functional form of
the rule is fixed by the first three moments rather than fitted to packing
fractions.

For a binary mixture, subscripts $S$ and $L$ denote the small and large
spheres, respectively. Defining the diameter ratio
$q=\sigma_L/\sigma_S>1$ and the large-particle volume fraction $\cL$,
Eq.~\eqref{eq:rule0} becomes
\begin{equation}
\label{eq:rule}
Y(q,\cL)=K\,\lambda(q,\cL),
\quad
\lambda(q,\cL)=
\frac{\cL+(1-\cL)q^2}
     {\left[\cL+(1-\cL)q\right]^2}.
\end{equation}
For fixed
$\cL<1$, Eq.~\eqref{eq:rule} recovers the exact infinite-size-ratio
limit on the non-rattler branch~\cite{F31}:
\beq
\lim_{q\to\infty}Y(q,\cL)=\frac{K}{1-\cL}.
\eeq
This exact limit identifies $K$ as the coefficient approached as
$q\to\infty$; it does not imply that the same coefficient describes
mixtures at finite size ratio. The finite-$q$ behavior is the question
addressed below.

\begin{figure}[t]
\includegraphics[width=\columnwidth]{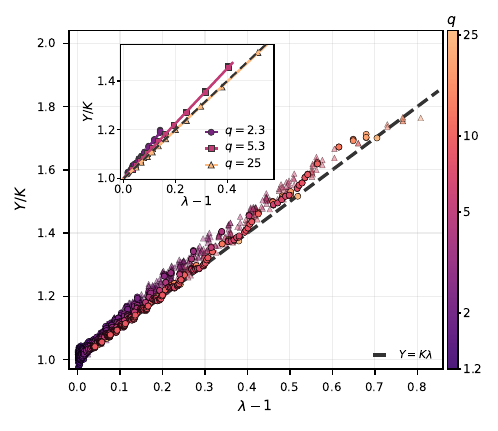}
\caption{\label{fig:lin}%
Packing fractions plotted in the variables of Eq.~\eqref{eq:rule}. The
dashed line shows the rule, with unit slope through $(0,1)$. Circles denote
the \emph{fixed-$q$ sweeps}, in which composition varies at fixed diameter
ratio; faded triangles denote the \emph{random sampling} of $q$ and $\cL$.
Color indicates $q$. Inset: the fixed-$q$ sweeps at $q=2.3$, $5.3$, and
$25$, with their fitted slopes. Each sweep is linear, but its slope exceeds
that of the rule and decreases toward it as $q$ increases.}
\end{figure}

\textit{Finite-size corrections to the moment rule}---We analyzed $1{,}613$ binary packings generated with
\texttt{rcpgenerator}~\cite{rcpgenerator}, spanning diameter ratios
$1.2\leq q\leq25$ and large-sphere volume fractions
$0.01\leq\cL\leq0.50$. The packings contain between $3\times10^2$ and
$3\times10^6$ particles. All lie below the composition at which the large
spheres form a load-bearing network and the small spheres rattle in its
interstices~\cite{PSG17,BCPZ10}; that regime corresponds to a different
packing problem. Because each packing is subject to finite-size effects,
we scale its packing fraction to a common monodisperse reference,
$\phimono=0.646$. Appendix~A describes the sampling procedure and this
rescaling.

Figure~\ref{fig:lin} shows the packing fractions in the variables of
Eq.~\eqref{eq:rule}. The data follow the rule's linear trend but lie
increasingly above it as $\lambda$ grows. The inset resolves the
fixed-$q$ sweeps: each is linear in $\lambda-1$, but the fitted slope
exceeds the unit slope predicted by the rule and decreases as $q$
increases.

To describe this size-ratio dependence, we replace the coefficient
implicit in the moment rule with a general coefficient:
\begin{equation}
\label{eq:amod}
\frac{Y}{K}
=1+a(q)\left[\lambda(q,\cL)-1\right].
\end{equation}
Setting $a(q)=1$ recovers Eq.~\eqref{eq:rule}. The coefficient $a(q)$ can be identified as
the slope in the dilute-large-sphere limit, $\cL\to0$. Writing the
correction in terms of $\lambda-1$ preserves the monodisperse reference at
both $\cL=0$ and $\cL=1$, where $\lambda=1$. Equation~\eqref{eq:amod}
therefore parameterizes the observed correction but does not explain its
origin. The next step is to identify the microstructural feature that
determines $a(q)$.

\begin{figure}[t]
\includegraphics[width=\columnwidth]{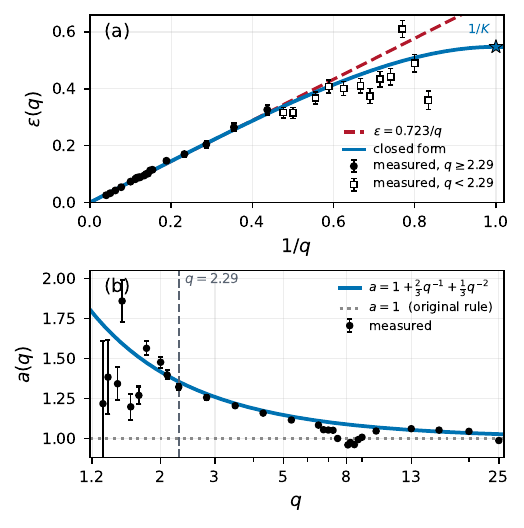}
\caption{\label{fig:mech}%
(a) The excess-volume coefficient $\varepsilon(q)$ from
Eq.~\eqref{eq:epsdef}, measured in dilute packings and plotted against
$1/q$. The filled points determine the coefficient $\cc$ in the
large-$q$ asymptote; the open points are not used in that estimate. The
dashed line shows the asymptotic form, while the solid curve is the
closed-form continuation, which approaches the boundary value
$\varepsilon(1)=1/K$ (star). (b) Slopes implied by the closed form
compared with the measured slopes. The extracted slopes at $q=1.20$,
$1.25$, and $1.40$---$6.73$, $-0.06$, and $2.64$, respectively---fall outside
the plotted range; near $q=1$, the vanishing lever arm in $\lambda$
makes these estimates unreliable. Error bars in both panels show
within-scan reproducibility.}
\end{figure}

\textit{Local geometry around a large inclusion}---We characterize the local structure by tessellating the packings with a
radical Voronoi construction~\cite{A87,R09b}, which provides a
geometrical measure of the local environment~\cite{YZKW21}.
The tessellation, cell assignments, and definitions of the measured
local quantities are detailed in Appendix~B.
The cells
are grouped into three regions: the cell of each large sphere, with
local volume fraction $\phiL$; a shell of small spheres whose centers
lie within one small-sphere diameter of the large-sphere surface, with
packing fraction $\phi_{\rm sh}$; and the remaining small-sphere cells,
which form the bulk and have average volume fraction $\phib$. The
levelization procedure described in Appendix~A sets $\phib$ to the
common reference value $\phimono$ at every $q$.

The shell thickness is chosen to match the distance over which
wall-induced structure decays, approximately $0.77\,\sigma_S$
in three dimensions~\cite{DW09}. Looser packing near a boundary is a
classical wall effect in granular packing models~\cite{R22}; its
contribution depends both on the volume of the affected region and on
its packing fraction. Here these are characterized by two measured
quantities: $r=\phi_{\rm sh}/\phib$, the shell packing fraction
relative to the bulk, and $A_0$, the shell-cell volume per unit volume
of large spheres. Since the three classes of cells tile space, their
volume-weighted contributions determine the total packing fraction.
Using $\phib=\phimono$, we obtain, to first order in the large-sphere
volume fraction $\cL$,
\begin{subequations}
\begin{equation}
\label{eq:eps}
\frac{1}{\phi}
=\cL+\frac{1-\cL}{\phimono}
+\varepsilon(q)\,\cL+O(\cL^2),
\end{equation}
\begin{equation}
\label{eq:epsdef}
\varepsilon(q)
=\frac{1}{\phiL}-1
+\frac{A_0}{\phimono}\left(\frac{1}{r}-1\right).
\end{equation}
\end{subequations}
The first two terms in Eq.~\eqref{eq:eps} correspond to the reference
assumptions that each large sphere fills its own cell and that the
small spheres away from its surface pack at $\phimono$. The term
proportional to $\varepsilon(q)$ accounts for the excess volume
associated with the local structure around the inclusion, relative to
those assumptions, per unit volume of large spheres.

Equation~\eqref{eq:eps} follows from the cell-volume decomposition,
whereas Eq.~\eqref{eq:amod} retains the thermodynamic form of
Eq.~\eqref{eq:rule} but allows its coefficient to vary with $q$.
Expanding Eq.~\eqref{eq:amod} to first order in $\cL$ gives
\begin{equation}
\label{eq:amod_expansion}
\frac{1}{\phi}
=\frac{1}{\phimono}
-\frac{a(q)}{K}\left(1-\frac{1}{q}\right)^2\cL
+O(\cL^2),
\end{equation}
where we have used $\lambda=1+(1-1/q)^2\cL+O(\cL^2)$. Matching the coefficients
linear in $\cL$ in Eqs.~\eqref{eq:eps} and
\eqref{eq:amod_expansion} yields
\begin{equation}
\label{eq:ident}
a(q)=\frac{\beta(q)}{(1-1/q)^2},
\quad
\beta(q)\equiv1-K\,\varepsilon(q).
\end{equation}
Thus, the coefficient in the moment-based relation is connected
directly to a quantity measured from the tessellation. This is a
structural interpretation of the relation, rather than an additional
correction appended to it. The matching is exact to first order in
$\cL$ for consistently defined quantities. The identification
$\phib=\phimono$ is exact at $\cL=0$; we assume that changes in the bulk
make no first-order contribution.

We measured $\varepsilon(q)$ by applying the tessellation to dilute
packings at $\cL=0.05$; Fig.~\ref{fig:mech}(a) plots the result against
$1/q$. At moderate and large size ratios, corresponding to small
$1/q$, the measurements follow a line through the origin. At smaller
$q$, they depart from this trend and show greater scatter. The
large-$q$ behavior can be understood from the shell contribution in
Eq.~\eqref{eq:epsdef}: it depends on both the amount of loosely packed
material around the inclusion, measured by $A_0$, and its relative
packing fraction, measured by $r$.

The disturbed layer extends to the farthest shell-particle center, at a
distance $(1+3/q)$ times the large-sphere radius. Its volume, relative
to that of the large sphere, is therefore
$G(q)=\left(1+{3}/{q}\right)^3-1$.
If this layer packs approximately uniformly at $\phi_{\rm sh}$, then
$A_0\simeq\phi_{\rm sh}G(q)$, and the shell term in
Eq.~\eqref{eq:epsdef} becomes approximately $G(q)(1-r)$. Consistent
with this estimate, the measured ratio
$A_0/[\phi_{\rm sh}G(q)]$ ranges from $0.83$ at $q=2.29$ to $1.11$ at
$q=25$. As the inclusion approaches a locally flat wall, the deficit
$1-r$ tends toward the wall value measured in Ref.~\cite{DW09}, while
$G(q)\sim9/q$. The shell contribution therefore scales with the
inclusion's surface-to-volume ratio, motivating an inverse-size-ratio
dependence.

The large sphere's own cell gives a higher-order contribution. In a
radical tessellation, the face separating a large sphere from a
touching small sphere lies on the large sphere's surface. The cell
therefore follows that surface, and its vacancy $1-\phiL$ arises from
curvature; it vanishes as the surface becomes locally flat. This
contribution is consequently expected to scale as $1/q^2$, leaving the
disturbed shell as the leading contribution to the excess volume. These
are geometric scaling arguments, not derived asymptotic laws; both
contributions vanish as $q\to\infty$.

For the twenty size ratios with $q\geq2.29$, the product
$\varepsilon(q)q$ is approximately constant within the variability
among scans:
$
\varepsilon(q)q=0.723\pm0.035$.
The lower end of this range marks where the measured product becomes
approximately independent of $q$; it was not chosen in advance.
Consequently,
\begin{equation}
\label{eq:beta}
\beta(q)\simeq1-\frac{\cc}{q},
\qquad
\cc=K\,\varepsilon(q)q\simeq1.32.
\end{equation}
The value of $\cc$ is obtained from the tessellation at $\cL=0.05$,
independently of fitting to packing fraction
data. Reference~\cite{B25} obtained $\alpha=1.365$ by fitting binary packing
fractions against composition at size ratios $q=5$ and $10$, and conjectured
$\alpha=2-f$, with $f\approx0.635$ the monodisperse value used there; here the same
constant is obtained from the tessellation, $\cc=1.319$. A weak residual trend
remains: a least-squares fit against $1/q$ gives a slope of
$0.173\pm0.073$. We do not include this trend in the model.

\begin{figure}[t]
\includegraphics[width=\columnwidth]{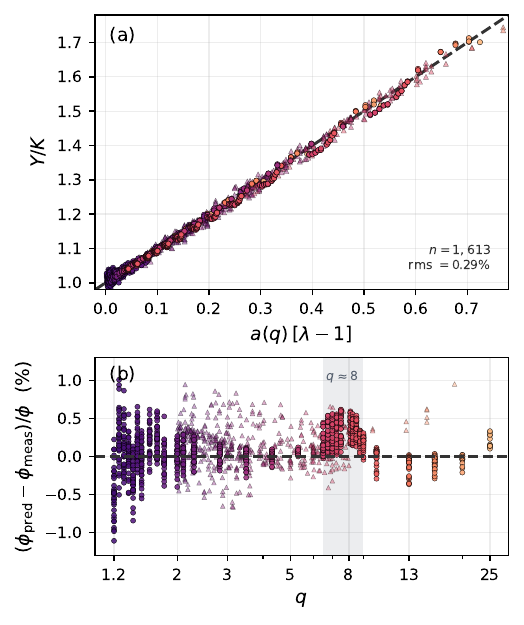}
\caption{\label{fig:col}%
(a) All $1{,}613$ packings in the coordinates of Fig.~\ref{fig:lin}, with
$\lambda-1$ replaced by $a(q)[\lambda-1]$ from Eq.~\eqref{eq:closed}.
The dashed line has unit slope. The data lie above this line in
Fig.~\ref{fig:lin} but collapse onto it here. (b) Residuals plotted
against diameter ratio $q$; the abscissa also provides the color scale
in panel (a). The shaded region, $6.5<q<9$, marks the systematic
departure discussed in the text.}
\end{figure}

\textit{A closed-form correction and its predictive performance}---The asymptotic form in Eq.~\eqref{eq:beta} cannot hold down to $q=1$:
$\beta=1-\cc/q$ becomes negative for $q<\cc$, implying a negative slope.
A continuation must also satisfy the monodisperse boundary condition.
At $q=1$, the two particle sizes coincide and $\phi\to\phimono$; hence
$\varepsilon(1)=1/K$ and $\beta(1)=0$. We impose this condition together
with $\beta'(1)=0$. Rounding $\cc$ to $4/3$, consistent with the measured
value to within one standard error, and adding a term $\cc_2q^{-n}$ gives
$\cc_2=1/3$ and $n=4$ within this chosen form. The resulting expression is
\begin{equation}
\label{eq:closed}
a(q)
=\frac{1-\frac{4}{3}q^{-1}+\frac{1}{3}q^{-4}}
       {(1-q^{-1})^2}
=1+\frac{2}{3q}+\frac{1}{3q^2}.
\end{equation}
It is regular at $q=1$, where $a(1)=2$. This form is close to the
asymptotic expression proposed in Ref.~\cite{B25}, which was obtained
by a different route and does not impose the monodisperse boundary
condition. Figure~\ref{fig:mech} compares the continuation with
measurements at size ratios below those used to determine $\cc$. Near
$q=1$, extracting a slope is ill-conditioned, so the packing fraction
itself provides the more reliable comparison.

Under the uncorrected rule nearly all the data lie above its unit-slope line
[Fig.~\ref{fig:lin}], with a systematic offset set by $q$. Applying $a(q)$ from
Eq.~\eqref{eq:closed} centers the data on that line [Fig.~\ref{fig:col}(a)] and halves
the spread about it, to $0.010$ in $Y/K$. Overall this reduces the prediction error from
$0.69\%$ to $0.29\%$ of the mean packing fraction.

Figure~\ref{fig:col}(b) shows the residuals as a function of $q$. At
$q\lesssim2$, the packings contain the fewest particles; both the
packing-to-packing variation in $\phi$ and the uncertainty in the
monodisperse reference are therefore larger.

A systematic departure remains near $q\approx8$. The measured slopes
fall below the closed-form curve in Fig.~\ref{fig:mech}(b), while the
residuals increase over the same range in Fig.~\ref{fig:col}(b). The
associated depression in $\phi$ is about $2\times10^{-3}$. It begins
just above $
q^*=1/({2}/{\sqrt{3}}-1)\simeq 6.46$,
the size ratio at which a small sphere can first pass through the
aperture formed by three mutually touching large spheres; the
classical binary-packing literature places this threshold near $6.5$~\cite{M61}. This proximity suggests a possible direction for further
study, but does not establish a mechanism.
The large-$q$ limit requires the slope to return to the predicted curve, since the description becomes exact as $q\to\infty$. Consistent with this constraint, the measured slope recovers by $q\simeq10$ and crosses the predicted curve by $q=13$.
Outside the interval the prediction is centered on the trend; within it the
mean offset in $\phi$ is $+2.0\times10^{-3}$.

\textit{Conclusion}---We have connected the finite-size-ratio correction
to a moment-based relation for binary sphere packings with the local
geometry around a large inclusion. Radical Voronoi analysis identifies
the excess volume associated predominantly with the surrounding layer of
small particles as the leading structural contribution in the
dilute-inclusion limit. The interfacial geometry provides a scaling
explanation for the observed inverse-size-ratio dependence.

Together, Eqs.~\eqref{eq:amod} and \eqref{eq:closed} provide a simple
practical prescription for predicting the random close packing fraction of a binary
mixture. The moment-based relation has a thermodynamic
motivation, while its finite-size-ratio correction is connected to a
measurable local-structure contribution. Across the studied range,
$1.2\leq q\leq25$ and $0.01\leq\cL\leq0.50$, this prescription gives a
root-mean-square deviation of $0.29\%$ of the mean packing fraction. Its accuracy is
not uniform: a systematic departure remains at $6.5<q<9$, where the
depression in $\phi$ is about $2\times10^{-3}$. The geometrical argument
establishes the origin of the correction in the dilute limit; the
prediction at finite composition is supported by comparison with the
simulations.

An interesting direction for future work is to test whether the
structure-based correction can be extended to mixtures with three or
more particle sizes, or to continuous size distributions.

\begin{acknowledgments}
A.S. acknowledges financial support from Grant No.~PID2024-156352NB-I00 funded by MCIU/AEI/10.13039/501100011033 and by ERDF/EU.
\end{acknowledgments}

\section*{Data Availability}
The data that support the findings of this study were
generated by numerical simulations. The source code used to generate the packings is
publicly available~\cite{rcpgenerator} (\url{https://github.com/KD-physics/RCPGenerator}),
and the generation parameters are given in Appendix A.

\section*{Conflicts of Interest}
The authors have no conflicts of interest to disclose.

\section*{AI Use Disclosure}
The authors developed the theoretical framework, formulated the scientific questions, and interpreted the findings, with occasional AI assistance in the interpretation of results. K.W.D. used Claude Opus 5.5 (Anthropic) and Codex Astra High (OpenAI) through their respective command-line interfaces, specifying the packings to be generated and the analyses to be performed, and directing and evaluating the work throughout. Under this direction, Claude executed the packing simulations, performed the numerical analyses, generated the figures, and drafted and revised the manuscript. Codex was used independently to audit the simulation and analysis code, verify the mathematical formulations, and assess consistency and traceability between the source materials, computational implementation, numerical results, and manuscript. All authors reviewed and edited the entire manuscript and take full responsibility for its content.

\bibliography{liquid}

\onecolumngrid
\vspace{\columnsep}
\begin{center}
\textbf{\large{ \ End Matter \ }}
\end{center}
\vspace{\columnsep}
\twocolumngrid

\setcounter{equation}{0}
\setcounter{figure}{0}
\setcounter{table}{0}
\renewcommand{\theequation}{A\arabic{equation}}
\renewcommand{\thefigure}{A\arabic{figure}}

\appendix

\emph{Appendix A: Packing generation and levelization}---We generated the binary packings with \texttt{rcpgenerator}~\cite{rcpgenerator}
(\url{https://github.com/KD-physics/RCPGenerator}) in periodic cubic boxes. The analysis uses $1{,}613$ binary packings,
collected with two sampling strategies; a further $62$ monodisperse packings serve as
references.

The first strategy consists of fixed-$q$ composition sweeps. We sampled
32 diameter ratios between $q=1.20$ and $25$, with finer spacing in the
range $6.5\leq q\leq9$. At each ratio, we generated packings at 12
compositions between $\cL=0.05$ and $0.45$, using three independent
seeds, and at every ratio except $q=25$, two monodisperse reference packings
at the same particle count, giving 62 references in all. The largest ratios were sampled differently: at $q=20$
we generated $14$ packings across six compositions, and at $q=25$ we used
one seed per composition. This strategy yielded $1{,}106$ binary packings.

For these sweeps, the number of small spheres was set to
$N_{S}=190q^3$, rather than holding the total particle count
fixed. At $\cL=0.05$, this choice gives approximately ten large spheres
at each $q$, allowing a comparable number of inclusions to be sampled
across size ratios. The total particle count consequently increases
with $q$, from $338$ particles at $q=1.2$ to $2.97\times10^6$ at
$q=25$.

The second strategy sampled particle count, diameter ratio, and
composition at random. It yielded 507 additional packings, restricted
to $q>2$, $\cL\leq0.5$, and more than $2{,}000$ particles.

The monodisperse reference packing fraction varies slightly with system
size. Across the reference packings, $\phimono$ rose from $0.6317$ to
$0.6456$. To place all fixed-$q$ sweeps on a common background, we
rescaled each packing fraction by
\begin{equation}
\label{eq:rescale}
s(q)=\frac{\phi_{\rm ref}}{\phimono(q)},
\qquad \phi_{\rm ref}=0.646.
\end{equation}
The resulting scale factors range from $1.0006$ to $1.0226$, and the
common reference gives $K=1.8249$.

We use a multiplicative rescaling because the packing fraction is
determined by a volume-weighted sum of reciprocal local packing
fractions:
\beq
\frac{1}{\phi}=\sum_i\frac{w_i}{\phi_i},
\quad \sum_i w_i=1.
\eeq
Scaling each local fraction $\phi_i$ by the same factor $s(q)$ scales
the total packing fraction by that factor while preserving the ratios
$r$ and $A_0$ defined in Appendix~B. An additive shift would not
preserve those ratios. For the randomly sampled mixtures, we instead
used the size-dependent monodisperse reference
\beq
\phimono(N)=0.6473-0.0956\,N^{-1/3},
\eeq
fitted to the monodisperse packings.

We did not rescale the local fraction $\phiL$ of a large sphere. The
finite-size correction being removed is associated with the
small-sphere background, whereas the large sphere's radical Voronoi
cell is set by its immediate neighbors. In addition, $\phiL$ is
bounded above by unity; its measured values already reach $0.9974$ and
$0.9983$ at $q=20$ and $25$, respectively. Rescaling these values could
violate that bound. This choice affects the first-order correction:
relative to rescaling every term, leaving $\phiL$ unchanged shifts
$1/\phi$ by $(\cL/\phiL)(1-1/s)$ and changes the coefficient $\cc$ in the main text from
$1.2595$ to $1.3186$.

\emph{Appendix B: Measuring the local structure}---We used radical Voronoi tessellation to divide each packing into cells
that tile the periodic box and account for the different sphere
radii. The tessellations were computed with VORO++~\cite{R09b} through
the \texttt{pyvoro} Python interface (version $1.3.4$;
\url{https://github.com/mmalahe/pyvoro}). At the largest size ratios,
storing the full periodic tessellation was impractical. We therefore
tessellated a region around one large sphere, including a buffer of
surrounding particles. We selected the buffer width by comparison
with packings for which the full periodic tessellation was available.
At the chosen width, cell volumes from the cropped and full calculations
agreed to a maximum relative difference of $3.5\times10^{-10}$ across $13{,}825$ cells.

We assigned the cells to three groups: large-sphere cells, shell cells,
and bulk small-sphere cells. A small sphere of diameter $\sigma_S$
belongs to the shell of a large sphere of diameter $\sigma_L$ if the
gap between their surfaces is less than $\sigma_S$. Equivalently, the
distance between their centers is less than
$\sigma_L/2+3\sigma_S/2$. Each small sphere was assigned to at most one
shell: if it met the criterion for more than one large sphere, we
assigned it to the one with the smallest surface-to-surface gap. This
makes the groups a partition of the particles rather than a count of
overlapping shell memberships. Counting all memberships instead would
change the coefficient $\cc$  from $1.3186$ to $1.3414$.

We measured the three groups at $\cL=0.05$, the most dilute composition
in each sweep. Each box then contains ten large spheres, sufficiently
separated to place each inclusion in an essentially undisturbed
small-sphere background.

For each group, its local packing fraction is the total particle volume
divided by the total Voronoi-cell volume. For equal-sized particles this
is $n/\sum_i(1/\phi_i)$, where $n$ is the number of particles in the
group and $\phi_i$ is the local packing fraction of particle $i$.
This volume-based definition differs from the arithmetic mean of the
individual $\phi_i$ by about $0.002$.

The quantities $\phiL$, $\phi_{\rm sh}$, and $\phib$ were obtained from
the Voronoi cells. By contrast, $A_0$ was obtained directly from the
particle positions: it is the total volume of small spheres assigned
to the shell, divided by the total volume of large spheres. To compute
it, we find each small sphere's surface-to-surface gap to every large
sphere, assign the small sphere to the large sphere with the smallest
gap, and include it in the shell if that gap is less than one
small-sphere diameter.

\end{document}